\documentclass[aps,pre,twocolumn,10pt]{revtex4-2}
\usepackage[T1]{fontenc}
\usepackage{amsmath}
\usepackage{graphicx}
\usepackage{newtxtext,newtxmath}
\usepackage{microtype}
\usepackage[letterpaper,hmargin=0.63in,vmargin=0.76in]{geometry}
\usepackage[colorlinks=true,linkcolor=blue,citecolor=blue,urlcolor=blue]{hyperref}
\usepackage{orcidlink}
\hypersetup{
  pdftitle={Mean-field dynamics of coupled oscillators with switching interactions},
  pdfauthor={Shaoqing Chen, Ruyu Yang, Chuangqi Ma, and Chunming Zheng}
}

\AddToHook{cmd/frontmatter@RRAPformat/before}{\vspace{6pt}}
\AddToHook{cmd/frontmatter@abstract@produce/before}{\vspace{5pt}}

\AddToHook{cmd/frontmatter@abstract@produce/after}{%
  \par\medskip
  {\centering\footnotesize
   \textcopyright\ 2026 American Physical Society.\quad
   Published in \href{https://doi.org/10.1103/3k55-p1h6}{Phys. Rev. E \textbf{114}, 064216 (2026)}.\quad
   DOI: \href{https://doi.org/10.1103/3k55-p1h6}{10.1103/3k55-p1h6}\par}\vspace{6pt}%
}

\begin{document}
\raggedbottom
\title{Mean-field dynamics of coupled oscillators with switching interactions}
\author{Shaoqing Chen\,\orcidlink{0009-0008-8970-8668}}
\affiliation{School of Physics and Astronomy, \href{https://ror.org/0040axw97}{Yunnan University}, Kunming 650091, China}
\author{Ruyu Yang\,\orcidlink{0009-0008-6536-8152}}
\affiliation{School of Physics and Astronomy, \href{https://ror.org/0040axw97}{Yunnan University}, Kunming 650091, China}
\author{Chuangqi Ma\,\orcidlink{0009-0004-7101-9873}}
\affiliation{School of Physics and Astronomy, \href{https://ror.org/0040axw97}{Yunnan University}, Kunming 650091, China}
\author{Chunming Zheng\,\orcidlink{0000-0002-9796-1355}}
\email[Contact author: ]{cmzheng@ynu.edu.cn}
\affiliation{School of Physics and Astronomy, \href{https://ror.org/0040axw97}{Yunnan University}, Kunming 650091, China}

\begin{abstract}
We investigate a generalization of the Kuramoto model where oscillators dynamically switch between two subpopulations, namely an attractive group with positive coupling and a repulsive group with negative coupling, via a continuous-time Markov process. Because this switching process invalidates the standard Ott-Antonsen ansatz, we propose a \emph{multi-Poisson method} to derive low-dimensional equations by representing phase distributions as superpositions of multiple Poisson kernels with dynamically evolving weights. By employing this method, we capture distinct phase distributions and order parameters of the model across various switching rates. Notably, there exists an intermediate critical switching rate at which the order parameter of the repulsive group vanishes. This specific rate also marks the threshold for the abrupt transition of the phase difference between the two subpopulations from $\pi$ to $0$. Furthermore, this switching mechanism bridges two models by Hong and Strogatz, both of which feature positive and negative couplings: in the fast-switching limit, it is macroscopically equivalent to the model [\href{https://doi.org/10.1103/PhysRevE.85.056210}{Phys. Rev. E \textbf{85}, 056210 (2012)}], whereas at zero switching rate it reduces to the model [\href{https://doi.org/10.1103/PhysRevLett.106.054102}{Phys. Rev. Lett. \textbf{106}, 054102 (2011)}].
\end{abstract}

\maketitle

\section{Introduction}

The collective synchronization of coupled nonlinear oscillators is a fundamental phenomenon observed in various physical, biological, and social systems \cite{Pikovsky_Rosenblum_Kurths_2001,Boccaletti2018}. The Kuramoto model~\cite{kuramotoChemicalOscillationsWaves1984}, originally formulated to describe biological circadian rhythms \cite{WINFREE196715}, has served as an analytically tractable framework for investigating the mechanisms underlying these emergent behaviors. Over the past decades, its applicability has broadened, providing a theoretical basis for understanding systems such as Josephson junction arrays \cite{swiftAveragingGloballyCoupled1992,wiesenfeldSynchronizationTransitionsDisordered1996}, coupled laser arrays \cite{PhysRevLett.85.3809,totero2017anapole}, human crowd behavior \cite{nedaSoundManyHands2000,strogatzCrowdSynchronyMillennium2005}, and large-scale brain dynamics \cite{cabralMetastableOscillatoryModes2022,myrovHierarchicalWholebrainModeling2026}.

While the original Kuramoto model assumes strictly positive coupling strengths, Hong and Strogatz, inspired by opinion dynamics and spin glasses, extended the model to include both positive and negative interactions. This encompasses frameworks with both asymmetric \cite{hongKuramotoModelCoupled2011,PhysRevE.84.046202} and symmetric \cite{hongMeanfieldBehaviorCoupled2012} couplings. Such coupling heterogeneity has been shown to yield several dynamical states, including $\pi$-states and traveling waves.

Building on these static positive and negative couplings, a natural generalization in the context of opinion dynamics is to recognize that individual inclinations are not necessarily fixed. For instance, previous studies have considered scenarios where voters might shift between conformist and contrarian attitudes depending on environmental fluctuations \cite{jedrzejewskiImpactMemoryOpinion2018,javaroneSocialInfluencesOpinion2014}. This generalization shifts the model from quenched disorder to annealed disorder, thereby transforming the framework into a problem of time-dependent couplings.

Broadening this concept, time-varying networks have also been widely investigated. Many realistic networks evolve over time due to spatial mobility, fluctuating social ties, or synaptic plasticity \cite{ghoshSynchronizedDynamicsTimevarying2022}. Consequently, Kuramoto dynamics have been studied under temporal frameworks, including models where couplings are driven by external forces \cite{petkoskiKuramotoModelTimevarying2012}, evolutionary dynamics incorporating game theory \cite{antonioniCoevolutionSynchronizationCooperation2017,trippEvolutionaryKuramotoDynamics2022}, and adaptive coupling strengths inspired by neural plasticity \cite{PhysRevE.102.012219,bernerDesynchronizationTransitionsAdaptive2021,PhysRevE.89.032906}. Such extensions introduce an interplay between two distinct timescales within the system.

Here, we introduce an alternative time-varying coupling framework in which individual coupling properties undergo microscopic Markov jumps; essentially, the interaction rules at the individual level transition within a discrete state space. This Markov process could be extended to capture evolutionary or adaptive mechanisms by making the transition rates dependent on the macroscopic order parameter or microscopic phase differences, analogous to models that switch between positive and zero couplings via the Fermi rule \cite{antonioniCoevolutionSynchronizationCooperation2017}, though the various network structures considered in that study render analytical treatments difficult. However, as a first step, and to maintain analytical tractability, we focus on the simplest scenario of state-independent random switching on a fully connected network. While this framework naturally encompasses transitions between two distinct positive couplings, we specifically focus on the alternation between positive and negative couplings, which yields considerably richer dynamical behaviors.

In this paper, after deriving the exact moment hierarchy for the proposed model, we introduce a \emph{multi-Poisson method} to achieve a low-dimensional reduction of the macroscopic dynamics. This method offers a necessary alternative when the standard Ott-Antonsen ansatz \cite{ottLowDimensionalBehavior2008} is invalidated due to the dynamic mixing of subpopulations. We subsequently investigate the impact of the switching rate on collective behavior, demonstrating that the timescale of state switching can induce macroscopic structural transitions. Finally, we show how this framework unifies previously distinct static models, recovering the macroscopic behaviors of asymmetric and symmetric couplings at the limits of the switching timescale.

\section{Model}
\label{sec:model}

\begin{figure}[t]
    \centering
    \includegraphics[width=3.375in]{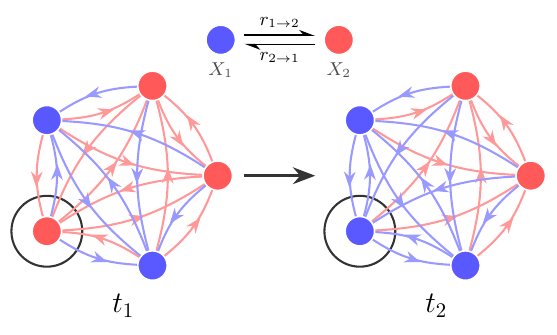}
    \caption{Schematic illustration of the dynamically switching oscillator network. Red (blue) nodes and their corresponding inward arrows denote oscillators in the attractive group 2 with $\varepsilon_2 > 0$ (repulsive group 1 with $\varepsilon_1 < 0$), illustrating how they receive external interactions based solely on their active state. From $t_1$ to $t_2$, a highlighted oscillator (black circle) stochastically switches from state $X_2$ to state $X_1$, dynamically rewiring its incoming connections. Note that we display five oscillators for a simpler illustration; the actual model assumes a fully connected network as $N \to \infty$.}
    \label{Fig:model}
\end{figure}

We assume that each oscillator independently switches its state between $X_1$ and $X_2$, which correspond to two subpopulations characterized by different coupling strengths. The phase evolution of the $i$th oscillator when it is in state $X_k$ is governed by the Kuramoto model:
\begin{equation}
    \dot{\varphi}_{i}^{(k)}=\omega _i+\frac{\varepsilon _k}{N}\sum_{m=1}^N \sin(\varphi _m-\varphi _{i}^{(k)}),\quad i=1,\ldots,N,
    \label{Eq:kuramoto}
\end{equation}
where $\varphi_{i}^{(k)}$ represents the phase of the $i$th oscillator, and $N$ is the total number of oscillators. $\varepsilon_k$ characterizes the coupling strength of subpopulation $k$, with $\varepsilon_1 < 0$ denoting the repulsive group and $\varepsilon_2 > 0$ the attractive group. The intrinsic natural frequency $\omega_i$ of each oscillator is assumed to be drawn from a certain frequency distribution $g(\omega)$.

For an individual oscillator, this dynamic switching is modeled as a continuous-time two-state Markov process:
\begin{equation}
    X_1\overset{r_{1\rightarrow 2}}{\underset{r_{2\rightarrow 1}}{\rightleftharpoons}}X_2,
    \label{Eq:markov}
\end{equation}
where $r_{1\rightarrow 2}$ and $r_{2\rightarrow 1}$ denote the individual switching rates from state $X_1$ to state $X_2$ and vice versa, respectively. As schematically illustrated in Fig.~\ref{Fig:model}, this setup endows the oscillators with fluctuating ``personalities,'' driving them to either align or antialign with the other oscillators upon switching. Hereafter, the subpopulation indices are denoted by $j, k \in \{1, 2\}$ unless otherwise specified.

\section{Derivation of the hierarchical moment equations}
\label{sec:hiera}
In the mean-field framework, Eq.~\eqref{Eq:kuramoto} can be rewritten as
\begin{equation}
     \dot{\varphi}_{i}^{(k)} = \omega_i + \varepsilon_k R \sin(\Phi - \varphi_i^{(k)}),
\end{equation}
where $R(t)$ and $\Phi(t)$ define the global complex order parameter $Z(t)$:
\begin{equation}
    Z=R\mathrm{e}^{\mathrm{i}\Phi }=\frac{1}{N}\sum_{m=1}^N{\mathrm{e}^{\mathrm{i}\varphi _m},}
    \label{Eq:def_Z}
\end{equation}
which quantifies the collective rhythm produced by the oscillator ensemble. We further define the subpopulation order parameter $z^{(k)}(t)$ for oscillators in group $k$ as
\begin{equation}
    z^{(k)} = \frac{1}{N_k}\sum_{i \in \mathcal{G}_k} \mathrm{e}^{\mathrm{i}\varphi_i^{(k)}},
\end{equation}
where $\mathcal{G}_k(t)$ denotes the set of oscillators currently in group $k$, and $N_k(t)$ is their total number. By introducing $p_k(t) = N_k(t) / N$ to denote the proportion of oscillators in subpopulation $k$ (satisfying $p_1 + p_2 = 1$), the global order parameter $Z(t)$ can be naturally expressed as a weighted sum of the subpopulation order parameters:
\begin{equation}
    Z = \sum_k{p_kz^{(k)}}.
\end{equation}
In the thermodynamic limit $N \to \infty$, the system can be described by the probability density function $f_k(\varphi, \omega, t)$ for each group $k$. The fractional population of each group becomes $p_k(t) = \iint f_k(\varphi, \omega, t) \mathrm{d}\varphi \mathrm{d}\omega$, and evolves according to the master equation:
\begin{equation}
    \frac{\partial p_k}{\partial t} = \sum_{j\ne k} \left( r_{j\rightarrow k}p_j - r_{k\rightarrow j}p_k \right).
    \label{Eq:p_evo}
\end{equation}
Consequently, the continuity equation governing the evolution of $f_k$ incorporates source terms on the right-hand side, representing the ensemble average of the microscopic Markov jump process:
\begin{equation}
    \frac{\partial f_k}{\partial t} + \frac{\partial}{\partial \varphi}(v_k f_k) = \sum_{j \neq k} \left( r_{j \rightarrow k} f_j - r_{k \rightarrow j} f_k \right).
\end{equation}

Here, $f_k$ is an unnormalized density function. It can be expressed as the product of the dynamic group fraction $p_k(t)$ and the normalized probability distribution $\rho_k(\varphi, \omega, t)$: $f_k = p_k \rho_k$. By applying the product rule $\partial_t f_k = p_k \partial_t \rho_k + \rho_k \partial_t p_k$ alongside Eq.~\eqref{Eq:p_evo}, we obtain the evolution equation for the normalized distribution:
\begin{equation}
    \frac{\partial \rho_k}{\partial t} + \frac{\partial}{\partial \varphi}\bigl( v_k \rho_k \bigr) = \sum_{j \neq k} r_{j \rightarrow k} \frac{p_j}{p_k} (\rho_j - \rho_k).
    \label{Eq:normaled_rho}
\end{equation}
This normalized formulation facilitates the subsequent introduction of the Fourier series expansion. The continuum velocity field $v_k(\varphi, \omega, t)$ is then defined as
\begin{equation}
     v_k = \omega + \varepsilon_k \sum^{2}_{j=1} \iint\sin(\varphi' - \varphi)p_j(t) \rho_j(\varphi', \omega', t) \mathrm{d}\varphi' \mathrm{d}\omega'.
\end{equation}
Similarly, the global order parameter takes the continuous integral form: $Z(t) = \sum_{k} \iint\mathrm{e}^{\mathrm{i}\varphi'} p_k(t) \rho_k(\varphi', \omega', t)\mathrm{d}\varphi' \mathrm{d}\omega'.$
By defining the complex mean-field coupling term $h_k=\left( \varepsilon _k/2 \right) Z$, the velocity field $v_k$ simplifies to
\begin{equation}
     v_k = \omega - \mathrm{i}h_k \mathrm{e}^{-\mathrm{i}\varphi} + \mathrm{i}h^*_k \mathrm{e}^{\mathrm{i}\varphi}.
\end{equation}

Next, we expand the normalized density function $\rho_k(\varphi, \omega, t)$ into a Fourier series incorporating the intrinsic frequency distribution $g(\omega)$:
\begin{equation}
    \rho_k(\varphi, \omega, t) = \frac{g(\omega)}{2\pi} \left[ 1 + \sum_{n=1}^{\infty} \left( a_n^{(k)}(\omega, t)\mathrm{e}^{-\mathrm{i}n\varphi} + \mathrm{c.c.} \right) \right],
    \label{Eq:fourier_expand}
\end{equation}
where $a_n^{(k)}(\omega, t) = \int g(\omega)^{-1} \rho_k(\varphi, \omega, t) \mathrm{e}^{\mathrm{i}n\varphi} \mathrm{d}\varphi$ represents the Fourier modes for the subpopulation with intrinsic frequency $\omega$, and c.c. denotes the complex conjugate. By substituting Eq.~\eqref{Eq:fourier_expand} into the normalized continuity equation~\eqref{Eq:normaled_rho}, the frequency distribution function $g(\omega)$ cancels out. Then, projecting the resulting equation onto each Fourier mode $\mathrm{e}^{\mathrm{i}n\varphi}$ via orthogonal integration, we obtain the hierarchical equations for the Fourier modes associated with each specific intrinsic frequency:
\begin{equation}
\begin{split}
    \dot{a}_{n}^{(k)} &= n\mathrm{i}\omega a_{n}^{(k)} + n h_k a_{n-1}^{(k)} - n h_k^* a_{n+1}^{(k)} \\
    &\quad + \sum_{j \neq k} r_{j \rightarrow k} \frac{p_j}{p_k} \left( a_{n}^{(j)} - a_{n}^{(k)} \right),
\end{split}
    \label{Eq:a_hier}
\end{equation}
where $a_{0}^{(k)}=1$ stems from the normalization condition.

\begin{figure}[t]
    \centering
    \includegraphics[width=3.375in]{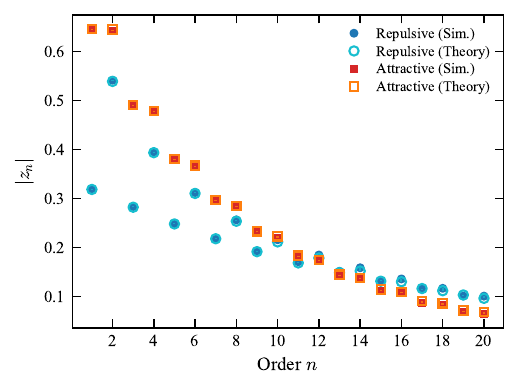}
    \caption{Magnitudes of the first 20 moments $|z_n|$ at the steady state for the repulsive and attractive groups. Filled symbols: microscopic simulations. Open symbols: theoretical solutions obtained by truncating Eq.~\eqref{Eq:Moment_hier} at $n=45$. Solid vertical lines: deviations between theory and simulation at each order. Parameters: $N=10^5$, $\gamma=0.05$, $\varepsilon_1=-2.0$, $\varepsilon_2=1.0$, $r_{2 \rightarrow 1}=0.05$, $r_{1 \rightarrow 2}=0.2$ [yielding a steady-state fraction $p_2^{\mathrm{s}}=0.8$, see Eq.~\eqref{Eq:P_steady}].}
    \label{Fig:moments}
\end{figure}

We now introduce the moments of the observable $\mathrm{e}^{\mathrm{i}\varphi}$, namely the Kuramoto-Daido order parameters~\cite{daidoOnsetCooperativeEntrainment1996} for group $k$, which are defined by averaging these modes over the frequency distribution:
\begin{equation}
    z_n^{(k)}(t)=\int_{-\infty}^{\infty} g(\omega)a_n^{(k)}(\omega, t)\mathrm{d}\omega.
    \label{Eq:KD_order}
\end{equation}
Assuming a Lorentzian distribution of frequencies, $g(\omega) = \gamma / \{\pi [(\omega - \omega_0)^2 + \gamma^2]\}$ (where $\omega_0$ represents the central frequency and $\gamma$ characterizes the half-width), simplifies this averaging. Provided all $a_n^{(k)}(\omega, t)$ can be analytically continued into the upper half of the complex $\omega$-plane, the continuous frequency integral can be evaluated explicitly via contour integration. According to the residue theorem, the integral is determined solely by the pole located at $\omega = \omega_0 + \mathrm{i}\gamma$, yielding $z_n^{(k)}(t)
= a_n^{(k)}(\omega_0+\mathrm{i}\gamma,t)$. Applying this result directly to the Fourier mode hierarchy~\eqref{Eq:a_hier} reduces the formulation to a hierarchy of macroscopic moments:
\begin{equation}
\begin{split}
    \dot{z}_{n}^{(k)} &= n(\mathrm{i}\omega_0 - \gamma)z_{n}^{(k)} + n h_k z_{n-1}^{(k)} - n h_k^* z_{n+1}^{(k)} \\
    &\quad + \sum_{j \neq k} r_{j \rightarrow k} \frac{p_j}{p_k} \left( z_{n}^{(j)} - z_{n}^{(k)} \right),
\end{split}
    \label{Eq:Moment_hier}
\end{equation}
where $z_{0}^{(k)}=1$ ensures the normalization condition. As shown in Fig.~\ref{Fig:moments}, this hierarchy is exact; numerical integration of Eq.~\eqref{Eq:Moment_hier} with a sufficiently high truncation order perfectly captures the microscopic steady-state statistics.

\section{Dimensional reduction by multi-Poisson method}
\label{sec:multi-poi}

\begin{figure*}[t]
    \centering
    \includegraphics[width=0.92\textwidth]{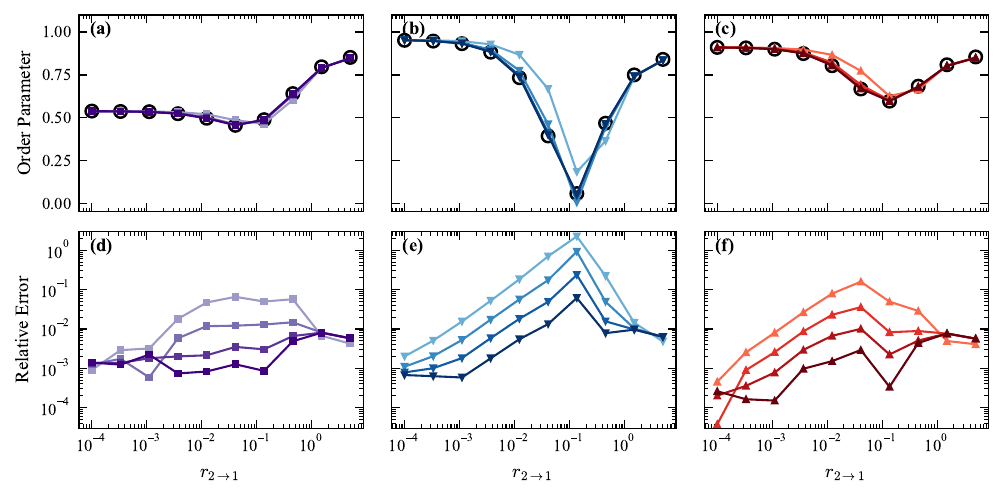}
    \caption{Steady-state order parameters and relative errors as a function of the switching rate $r_{2\rightarrow 1}$ ($10^{-4}$--$5$). The steady-state fraction of the attractive group is fixed at $p_2^{\mathrm{s}}=0.8$. (a)--(c) The steady-state magnitudes of the global order parameter $|Z|$, the order parameter of the repulsive group $|z^{(1)}|$, and the attractive group $|z^{(2)}|$, respectively. Microscopic simulation results are represented by open black circles. Analytical predictions derived from the $m$-Poisson reduction are denoted by solid lines with solid markers. Different hues indicate the components, while the color intensity within each hue denotes the number of superposed kernels $m$, increasing from 1-Poisson (lightest) to 4-Poisson (darkest). (d)--(f) Corresponding relative errors between the $m$-Poisson theoretical predictions and the microscopic simulations, defined as $|R_{\text{theory}} - R_{\text{micro}}| / R_{\text{micro}}$. Parameters: $N=50\,000$, $\gamma=0.05$, $\varepsilon_1=-2.0$, $\varepsilon_2=1.0$.}
    \label{fig:error}
\end{figure*}

The last term in Eq.~\eqref{Eq:a_hier} originates from the switching dynamics, which couples the Fourier modes of the two distinct subpopulations. Consequently, the standard OA ansatz~\cite{ottLowDimensionalBehavior2008}, $a_{n}^{(k)}=[a_{1}^{(k)}]^{n}$, cannot be directly applied. While the standard OA ansatz assumes that the oscillator distribution follows a single Poisson kernel, we now consider an extension by assuming that the distribution of each subpopulation is composed of a superposition of $m$ Poisson kernels, which, in terms of Fourier modes, is expressed as
\begin{equation}
    a_{n}^{(k)}(\omega, t) = \sum_{q=1}^{m} w_{k,q}(\omega, t)\bigl[\alpha_{k,q}(\omega, t)\bigr]^n.
    \label{Eq:m_superposition}
\end{equation}
Here, $m$ denotes the total number of superposed Poisson kernels. The complex variable $\alpha_{k,q}(\omega, t)$ represents the Poisson density defining the $q$th Poisson kernel manifold for subpopulation $k$ at a specific intrinsic frequency $\omega$, and $w_{k,q}(\omega, t)$ is its associated time-dependent complex weight. Because the switching interactions induce a continuous redistribution of the population, these weights vary over time but must strictly satisfy the normalization condition:
\begin{equation}
    \sum_{q=1}^{m} w_{k,q}(\omega, t) = 1.
\end{equation}
Through this formulation, all modes $a_n^{(k)}$ across the infinite hierarchy \eqref{Eq:a_hier} are parametrized by the same set of $2m-1$ independent complex variables (since the normalization condition eliminates one degree of freedom). Therefore, selecting the first $2m-1$ complex equations yields a closed system, which generally takes the form of integrodifferential equations for the moments defined in Eq.~\eqref{Eq:KD_order} under an arbitrary frequency distribution. Under this framework, the standard OA ansatz corresponds to the $m=1$ case, where the normalization condition sets $w_{k,1}=1$ and reduces the single complex unknown to $\alpha_{k,1} = a_1^{(k)}$, requiring only the first moment equation for closure.

Crucially, by assuming a Lorentzian distribution for $g(\omega)$, we apply the same contour integration method used in Sec.~\ref{sec:hiera}. Consequently, the variables evaluate to frequency-independent quantities $w_{k,q}(t)$ and $\alpha_{k,q}(t)$, allowing the Kuramoto-Daido order parameters to adopt an equivalent superposition form:
\begin{equation}
    z_{n}^{(k)}(t) = \sum_{q=1}^{m} w_{k,q}(t) [\alpha_{k,q}(t)]^n,
    \label{Eq:z=m_superposition}
\end{equation}
where the weights maintain the normalization condition $\sum_{q=1}^{m} w_{k,q}(t) = 1$. Through this frequency integration, the Fourier mode hierarchy for $a_n^{(k)}$ in Eq.~\eqref{Eq:a_hier}, to which the multi-Poisson ansatz was originally applied, directly transforms into the moment hierarchy for $z_n^{(k)}$ in Eq.~\eqref{Eq:Moment_hier}, thereby reducing the model to a closed system of ordinary differential equations.

\begin{figure*}[t]
    \centering
    \includegraphics[width=1.0\textwidth]{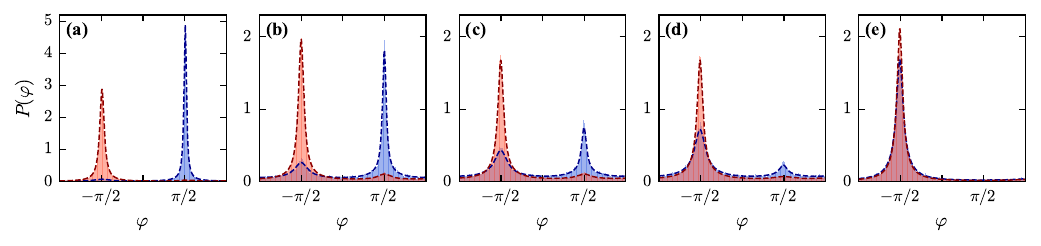}
    \caption{(a)--(e) Steady-state microscopic phase distributions (red fill: attractive group; blue fill: repulsive group; purple fill: overlap of the two distributions) for increasing switching rates $r_{2\rightarrow 1}$ ($0.01$, $0.05$, $0.116$, $0.3$, and $2.0$, respectively), compared with the 4-Poisson method results (red dashed line: attractive group; blue dashed line: repulsive group). The steady-state fraction of the attractive group is fixed at $p_2^{\mathrm{s}}=0.8$. Parameters: $N=10^5$, $\gamma=0.05$, $\varepsilon_1=-2.0$, and $\varepsilon_2=1.0$.}
    \label{Fig:Phase_dis}
\end{figure*}

Numerically, for each subpopulation, integrating the first $2m-1$ equations of the moment hierarchy Eq.~\eqref{Eq:Moment_hier} alongside the proportion dynamics Eq.~\eqref{Eq:p_evo}, and applying the $m$-term superposition Eq.~\eqref{Eq:z=m_superposition}, fully determines the temporal evolution of the $m$ Poisson densities and their associated $m$ weights. The order parameter and the phase distribution can subsequently be reconstructed via Eq.~\eqref{Eq:z=m_superposition}. In Fig.~\ref{fig:error}, we present the numerically calculated steady-state order parameters and their relative errors across varying switching rates, employing $m=1$ to $4$ superposed kernels. As expected, the overall approximation error decreases as the superposition number $m$ increases. The steady-state distribution also benefits progressively from increasing $m$, and the highly accurate reconstruction using $m=4$ is depicted in Fig.~\ref{Fig:Phase_dis}. Naturally, this improved accuracy comes at the cost of increased dimensionality and computational complexity.

Under the Lorentzian assumption, the resulting moment equations can be solved as a linear system to derive the explicit evolution equations for each dynamical variable, namely $w_{k,q}$ and $\alpha_{k,q}$. To compare with the order parameter equations of the model lacking switching interactions, it is instructive to present the simplified algebraic results for the $m=2$ superposition case, which already demonstrates sufficient accuracy as shown in Fig.~\ref{fig:error}. By truncating and closing the system using the first three moment equations, we obtain
\begin{equation}\label{Eq:2OA}
\begin{aligned}[b]
  \dot{w}_{k,1} &= \frac{3S_{2}^{(k)}(\alpha_{k,1}+\alpha_{k,2})
    -2S_{3}^{(k)}-6S_{1}^{(k)}\alpha_{k,1}\alpha_{k,2}}
    {(\alpha_{k,1}-\alpha_{k,2})^3}, \\[1ex]
  \dot{\alpha}_{k,1} &= (\mathrm{i}\omega_0-\gamma)\alpha_{k,1}
    + h_k - h_{k}^{*}\alpha_{k,1}^{2} \\
  &\quad + \frac{1}{w_{k,1}(\alpha_{k,1}-\alpha_{k,2})^2}
    \bigl[ S_{3}^{(k)} - S_{2}^{(k)}(\alpha_{k,1}+2\alpha_{k,2}) \\
  &\qquad + S_{1}^{(k)}\alpha_{k,2}(2\alpha_{k,1}+\alpha_{k,2}) \bigr], \\[1ex]
  \dot{\alpha}_{k,2} &= (\mathrm{i}\omega_0-\gamma)\alpha_{k,2}
    + h_k - h_{k}^{*}\alpha_{k,2}^{2} \\
  &\quad + \frac{1}{w_{k,2}(\alpha_{k,2}-\alpha_{k,1})^2}
    \bigl[ S_{3}^{(k)} - S_{2}^{(k)}(\alpha_{k,2}+2\alpha_{k,1}) \\
  &\qquad + S_{1}^{(k)}\alpha_{k,1}(2\alpha_{k,2}+\alpha_{k,1}) \bigr].
\end{aligned}
\end{equation}

In the above equations, $w_{k,1}(t)$ and $w_{k,2}(t)$ denote the instantaneous proportions of group $k$ governed by the corresponding kernel manifolds $\alpha_{k,1}(t)$ and $\alpha_{k,2}(t)$, respectively, and the weight normalization constraint implies $\dot{w}_{k,2}=-\dot{w}_{k,1}$. The term $S_{n}^{(k)}(t)$ represents the switching-induced coupling, obtained by substituting the 2-Poisson method into the switching term of the moment hierarchy [Eq.~\eqref{Eq:Moment_hier}]:
\begin{equation}
\begin{split}
    S_{n}^{(k)} &= \sum_{j\ne k} r_{j\rightarrow k}\frac{p_j}{p_k} \big[ (w_{j,1}\alpha _{j,1}^{n}+w_{j,2}\alpha _{j,2}^{n}) \\
    &\qquad - (w_{k,1}\alpha _{k,1}^{n}+w_{k,2}\alpha _{k,2}^{n}) \big].
\end{split}
\end{equation}
Note that when the switching rates are zero ($r_{j\rightarrow k}=0$), the coupling terms $S_n^{(k)}$ vanish. In this limit, $\dot{w}_{k,1}=0$, and the equations for $\dot{\alpha}_{k,1}$ and $\dot{\alpha}_{k,2}$ take the standard Ott-Antonsen form.

The superposition of Poisson kernels with complex weights is closely related to the Kato-Jones distribution (KJD) \cite{katoTractableInterpretableFourparameter2015}. Essentially, the KJD serves as a generalization of the Poisson kernel that can accommodate both symmetric and asymmetric phase distributions. It is worth noting that, as revealed by our numerical investigations, these initially complex weights asymptotically evolve into purely real numbers in our model. Recently, several studies have explored superpositions of Poisson kernels utilizing either real \cite{tyulkinaTwobunchSolutionsDynamics2019,engelbrechtOttAntonsenManifoldAttracting2020,ichikiDiversityDynamicalBehaviors2020} or complex weights \cite{tonjesLowdimensionalDescriptionEnsembles2020,cestnikHierarchyExactLowdimensional2022}. Some of these works identified novel invariant manifolds in systems where the standard OA ansatz is already applicable \cite{cestnikHierarchyExactLowdimensional2022, tyulkinaTwobunchSolutionsDynamics2019, engelbrechtOttAntonsenManifoldAttracting2020, ichikiDiversityDynamicalBehaviors2020}, while others successfully obtained analytical solutions in cases where the classical OA ansatz fails \cite{tonjesLowdimensionalDescriptionEnsembles2020}. Our framework falls into the latter category, as the presence of switching process renders the OA ansatz inapplicable. Formally, our approach utilizes \textit{Ansatz 1} from \cite{cestnikHierarchyExactLowdimensional2022}, which consists of a superposition of Poisson kernels with complex-valued weights. Conceptually, it follows the work in \cite{engelbrechtOttAntonsenManifoldAttracting2020,ichikiDiversityDynamicalBehaviors2020} by employing multiple superpositions to fit arbitrary distributions. However, a crucial distinction is that the aforementioned studies assume constant weights, whereas the weights in our model are dynamically evolving over time.

\begin{figure*}[t]
    \centering
    \includegraphics[width=0.92\textwidth]{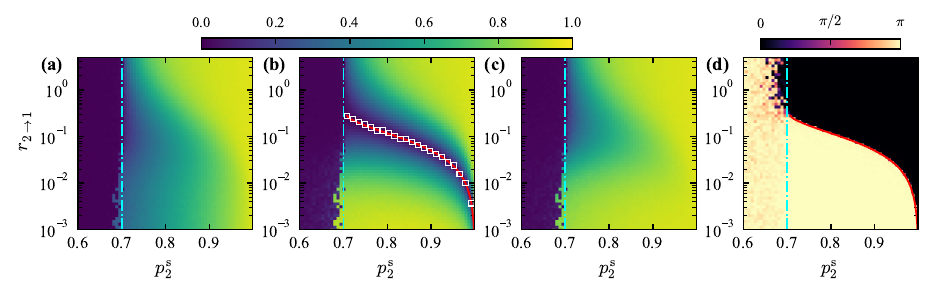}
    \caption{Stationary values of the order parameters as a function of $p_2^{\mathrm{s}}$ ($0.6$--$0.999$) and $r_{2\rightarrow 1}$ ($10^{-3}$--$5$). Order parameter magnitudes of (a) the global system, (b) the repulsive group, and (c) the attractive group. (d) Phase difference between the attractive and repulsive groups. The color code in the microscopic simulation heatmaps represents the magnitudes of the order parameters in panels (a)--(c), whereas in panel (d) it depicts the phase difference between the two subpopulations. All steady states were reached starting from a random uniform phase distribution. Cyan dashed line: the analytical critical fraction $p_2^{\mathrm{c}}$ derived from Eq.~\eqref{Eq:critial_p}. White open squares: points where the order parameter of the repulsive group vanishes (displayed at reduced density for visual clarity), determined numerically by locating the minimum of the order parameter for each $p_2^{\mathrm{s}}$. Red solid line in panels (b) and (d): points where the order parameter of the repulsive group vanishes, obtained from a denser parameter scan using the 4-Poisson method under the same parameters. Parameters: $N=20\,000$, $\gamma=0.05$, $\varepsilon_1=-2.0$, and $\varepsilon_2=1.0$.}
    \label{fig:Heatmap}
\end{figure*}

The physical intuition behind the linear decomposition in Eq.~\eqref{Eq:m_superposition} stems from the fact that random switching changes an oscillator's coupling state without resetting its phase. At intermediate switching rates, each subpopulation therefore consists of two main components: oscillators already aligned with their current group and recent arrivals still clustered near the phase of the other group. This coexistence produces the bimodal phase distributions in Figs.~\ref{Fig:Phase_dis}(b)--\ref{Fig:Phase_dis}(d). While a single Poisson kernel ($m=1$) is restricted to unimodal profiles, a two-kernel superposition ($m=2$) naturally captures both peaks with distinct heights and widths, and a few additional kernels ($m>2$) further refine the peak profiles and resolve the bridge of relaxing oscillators between them. In terms of the moments (Fig.~\ref{Fig:moments}), each kernel contributes a geometric series $\alpha^n$ ($|\alpha|<1$). With a phase difference of roughly $\pi$ between the two clusters, these contributions reinforce at even $n$ and cancel at odd $n$, accounting for both the geometric decay and the pronounced even-odd alternation of $|z_n|$ in Fig.~\ref{Fig:moments}. Because Eq.~\eqref{Eq:m_superposition} directly mirrors these features in both phase space and moment space, the expansion achieves high accuracy even with only a few kernels.

\section{Numerical results and theoretical analysis}
\label{sec:numerical}

This section investigates the long-term behavior of the model, specifically focusing on its dynamics at intermediate and limiting switching rates. For the microscopic simulations, Eq.~\eqref{Eq:kuramoto} was integrated using Heun's method. The natural frequencies $\omega_i$ were sampled from a Lorentzian distribution centered at zero ($\omega_0=0$) with a scale parameter $\gamma$. We primarily focus on a regime with stronger repulsive coupling ($\varepsilon_1=-2.0$ and $\varepsilon_2=1.0$), although the observed phenomena persist for other coupling strengths, including cases with weaker repulsion. The Markov process governed by Eq.~\eqref{Eq:markov} was implemented using the $\tau$-leaping method~\cite{caoEfficientStepSize2006}.

In the long-term stationary state, the group fractions converge to constant values $p_k^{\mathrm{s}}$ as dictated by Eq.~\eqref{Eq:p_evo}, which are determined by the ratio of the inflow rate to the total switching rate:
\begin{equation}
    p_k^{\mathrm{s}} =\frac{r_{j\rightarrow k}}{r_{k\rightarrow j}+r_{j\rightarrow k}}.
    \label{Eq:P_steady}
\end{equation}
We aim to explore the timescale effects induced by varying the switching rates while maintaining a constant group fraction $p_k^{\mathrm{s}}$, i.e., keeping the outcome of switching fixed but changing the intensity of the switching process. As implied by Eq.~\eqref{Eq:P_steady}, this can be achieved by simultaneously scaling both the inflow and outflow rates such that their ratio $r_{j\rightarrow k}/r_{k\rightarrow j}$ remains fixed.

\subsection{Complex dynamics at intermediate switching rates}

In the limit of slow switching rates, the system reduces to the Hong-Strogatz model \cite{hongKuramotoModelCoupled2011}, exhibiting either a $\pi$ state (characterized by a macroscopic phase difference of $\pi$) or a symmetry-breaking traveling wave state. However, in the intermediate switching regime, the steady-state phase distributions undergo significant structural changes, as illustrated in Fig.~\ref{Fig:Phase_dis} for different switching rates with fixed group fractions and coupling strengths. Notably, the distribution of the repulsive group transitions from a unimodal peak on one side, through a series of bimodal configurations (where the two peaks alternate in dominance), to a unimodal peak on the opposite side [Figs.~\ref{Fig:Phase_dis}(a)--\ref{Fig:Phase_dis}(e)]. During this transition, the order parameter of the repulsive group reaches 0 at a critical switching rate [Figs.~\ref{Fig:Phase_dis}(c) and~\ref{fig:error}(b)], which corresponds to a bimodal distribution. The attractive group also undergoes a bimodal structural transition; however, its order parameter remains non-zero throughout the process [Fig.~\ref{fig:error}(c)].

Furthermore, Figs.~\ref{Fig:Phase_dis}(a)--\ref{Fig:Phase_dis}(e) illustrate an abrupt transition in the macroscopic phase difference between the two subpopulations from $\pi$ to $0$. The critical point of this phase-difference transition corresponds exactly to the state where the order parameter of the repulsive group vanishes [Fig.~\ref{Fig:Phase_dis}(c)]. Across this critical switching rate, the locations of the phase cluster centers undergo an abrupt shift.

This phenomenon is further characterized through the parameter sweeps in the plane of the attractive group fraction $p_2^{\mathrm{s}}$ and the switching rate $r_{2\rightarrow 1}$ (Fig.~\ref{fig:Heatmap}), demonstrating its robustness across various parameter regimes. In the ordered regime, as the switching rate increases, the steady-state order parameter of the repulsive group drops to exactly zero before rising again. This nonmonotonic behavior defines a continuous boundary line in the parameter space [Fig.~\ref{fig:Heatmap}(b)]. Simultaneously, the abrupt transition of the phase difference from $\pi$ to $0$ forms a corresponding continuous boundary [Fig.~\ref{fig:Heatmap}(d)] that precisely coincides with the zero-order-parameter line. Although a simple analytical expression for this boundary is currently unavailable, the critical switching rate for any given $p_2^{\mathrm{s}}$ can be numerically identified by locating the minimum of the order parameter. This is evaluated using the high-order truncated moment hierarchy (e.g., truncated at order 30 to ensure accuracy) [Eq.~\eqref{Eq:Moment_hier}], or, more efficiently, via the lower-dimensional multi-Poisson method governed by Eqs.~\eqref{Eq:Moment_hier} and \eqref{Eq:m_superposition}, as depicted by the red solid lines representing the 4-Poisson ($m=4$) case in Fig.~\ref{fig:Heatmap}.

The system also exhibits a critical synchronization threshold. As a general trend across all switching rates, the global and subpopulation order parameters [Figs.~\ref{fig:Heatmap}(a)--\ref{fig:Heatmap}(c)] all undergo a transition from a disordered state to an ordered state as $p_2$ increases past a critical fraction $p_2^{\mathrm{c}}$. Remarkably, $p_2^{\mathrm{c}}$ is completely independent of the switching rate. This independence can be rigorously demonstrated by linearizing Eq.~\eqref{Eq:Moment_hier}. By truncating higher-order terms, applying the steady-state detailed balance relation $r_{j\rightarrow k}(p_j/p_k) = r_{k\rightarrow j}$ [derived from Eq.~\eqref{Eq:P_steady}], and setting the determinant of the resulting Jacobian matrix to zero, we obtain
\begin{equation}
    p_2^{\mathrm{c}}=\frac{2\gamma -\varepsilon _1}{\varepsilon _2-\varepsilon _1}.
    \label{Eq:critial_p}
\end{equation}
The disordered state remains stable only for $p_2 < p_2^{\mathrm{c}}$. This critical threshold perfectly aligns with that of the standard Hong-Strogatz model in the absence of switching dynamics \cite{hongKuramotoModelCoupled2011}.

\subsection{Dynamics in the fast-switching limit}
\label{subsec:limt_rate}

In the fast-switching limit ($r \to \infty$), a clear time-scale separation emerges between the rapid state transitions and the slower phase evolution. While phenomenologically this implies that each oscillator simply experiences a time-averaged effective coupling \cite{petkoskiKuramotoModelTimevarying2012}, the resulting dynamics can be derived rigorously from the moment hierarchy Eq.~\eqref{Eq:Moment_hier}. In this limit, the subpopulation fractions rapidly relax to their stationary distribution $p_k^{\mathrm{s}}$, given by Eq.~\eqref{Eq:P_steady}. Concurrently, to ensure that the time derivatives $\dot{z}_n^{(k)}$ remain finite, the local moments must rapidly homogenize across subpopulations, yielding $z_{n}^{(k)} \to z_n$ for all $k$ (notably, $z_1^{(1)} = z_1^{(2)} = z_1 = Z$). Multiplying the local hierarchy equations by $p_k^{\mathrm{s}}$ and summing over $k$, the switching terms identically vanish due to detailed balance, yielding the effective global moment equation:
\begin{equation}
    \dot{z}_n = n(\mathrm{i}\omega_0 - \gamma)z_n + n h_{\text{eff}} z_{n-1} - n h_{\text{eff}}^* z_{n+1},
    \label{Eq:High_rate_limt_z_n}
\end{equation}
where $h_{\text{eff}} = (\varepsilon_{\text{eff}}/2)Z$ represents the effective mean field. The multipopulation system thus reduces to an equivalent single-population model, governed by a stationary, weighted effective coupling strength:
\begin{equation}
    \varepsilon_{\text{eff}} = \varepsilon_1 p_1^{\mathrm{s}} + \varepsilon_2 p_2^{\mathrm{s}}.
\end{equation}

\begin{figure}[t]
    \centering
    \includegraphics[width=\columnwidth]{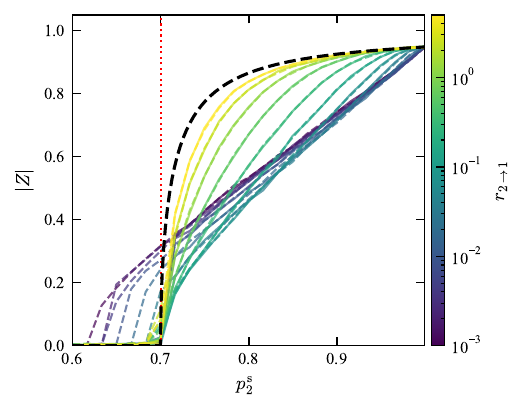}
    \caption{Order parameter $|Z|$ as a function of the $p_2^{\mathrm{s}}$ at various switching rates (indicated by different colors), with coupling strengths $\varepsilon_1=-2.0$ and $\varepsilon_2=1.0$. Solid and dashed lines correspond to steady states reached from a uniform phase distribution and a fully synchronized state (all phases zero), respectively. Black dashed line: the theoretical analytical curve in the fast-switching limit derived from Eq.~\eqref{Eq:limit_curve}. Red dotted line: the analytical critical fraction $p_2^{\mathrm{c}}$ given by Eq.~\eqref{Eq:critial_p}.}
    \label{Fig:Hysteresis}
\end{figure}

In its current form, Eq.~\eqref{Eq:High_rate_limt_z_n} perfectly admits the standard OA ansatz. This elegantly explains why the 1-Poisson method (OA ansatz) remains highly accurate at both the extremely low and high switching rate limits (Fig.~\ref{fig:error}). The steady-state solution for this effective single-population model is given by~\cite{ottLowDimensionalBehavior2008}
\begin{equation}
|Z|=
\begin{cases}
0, & \varepsilon_{\mathrm{eff}}\leqslant 2\gamma,\\[1ex]
\sqrt{1-\dfrac{2\gamma}{\varepsilon_{\mathrm{eff}}}},
& \varepsilon_{\mathrm{eff}}>2\gamma.
\end{cases}
    \label{Eq:limit_curve}
\end{equation}
It is straightforward to verify that the critical fraction marking the onset of synchronization perfectly matches $p_2^{\mathrm{c}}$ from Eq.~\eqref{Eq:critial_p}. We map these theoretical solutions onto the phase diagram in Fig.~\ref{Fig:Hysteresis}. As the switching rate increases, the steady-state order parameter curves progressively approach the analytical limit curve predicted by Eq.~\eqref{Eq:limit_curve}.

The macroscopic dynamics in the fast-switching limit, governed by Eq.~\eqref{Eq:High_rate_limt_z_n}, are mathematically identical to those of another established Kuramoto model lacking switching dynamics \cite{hongMeanfieldBehaviorCoupled2012}, despite their fundamental differences at the microscopic level. While our model relies on individual oscillators stochastically switching their coupling states over time, that model assigns static positive and negative couplings inside the mean-field summation, ensuring that every oscillator perceives an identical mean field. Conversely, at zero switching rate, our model reduces to that of Ref.~\cite{hongKuramotoModelCoupled2011}, where the coupling strength is positioned outside the summation symbol, causing the two types of oscillators to respond differently to the common mean field. Thus, the introduction of the switching mechanism in our framework establishes a continuous bridge between these two models proposed by Hong and Strogatz.

Figure~\ref{Fig:Hysteresis} further illustrates the crossover from a discontinuous to a continuous phase transition, where the hysteresis loop shrinks and ultimately vanishes as the switching rate increases. This behavior, requiring a sufficiently strong repulsive coupling, aligns with both the nonswitching model \cite{hongKuramotoModelCoupled2011} and universal parameter-driven crossovers in complex systems \cite{kuehnUniversalRouteExplosive2021}. Concurrently, the system exhibits a transition from a traveling wave to a $\pi$ state as the wave speed continuously drops to zero; in fact, the 2-Poisson method can already provide an excellent fit for the traveling wave state. While our reduction framework accurately captures these dynamical phenomena, pinpointing the exact analytical bifurcation boundaries governing these transitions presents a compelling topic for future work.

\section{Conclusion and discussion}
\label{sec:conclusion}
We generalized the Kuramoto model of globally coupled phase oscillators by introducing a mechanism where the coupling strength switches between positive and negative values; that is, the interactive behavior of each individual oscillator alternates between attraction and repulsion, governed by a continuous-time Markov process. After deriving the exact moment hierarchy, we introduced a multi-Poisson method as an extension of the standard OA ansatz. Specifically, the phase distribution of each subpopulation is represented as a superposition of $m$ Poisson kernels with associated time-dependent weights. By parametrizing the macroscopic state of each subpopulation with $2m-1$ independent complex variables, the infinite moment hierarchy can be exactly closed using the first $2m-1$ equations. Numerical simulations demonstrate that the approximation progressively improves as the number of superposed kernels $m$ increases; notably, even with just $m=2$, the approach already yields highly accurate results. The proposed multi-Poisson framework holds significant potential for analyzing other coupled oscillator models where the classical OA ansatz breaks down.

In our numerical study, we varied the overall switching rate while keeping the steady-state population ratio fixed to explore the timescale effects of the switching process. Under this controlled condition, we observed striking variations in both the distribution profiles and the order parameters, all of which are accurately captured by the 4-Poisson method. Notably, as the overall switching rate increases, the steady-state order parameter of the repulsive group first drops to zero before recovering. This phenomenon originates from how the switching rate alters the shape of the repulsive group's bimodal distribution: specifically, the shift of its dominant peak from one side to the other drives the repulsive group's order parameter through zero, precisely coinciding with an abrupt transition in the phase difference between the two groups from $\pi$ to $0$.

Furthermore, our framework sheds light on the physical connection between distinct mean-field formulations. While our model reduces to the static two-population model of Ref.~\cite{hongKuramotoModelCoupled2011} at zero switching rate, in the fast-switching limit, rapid state transitions decouple from the slower phase evolution. This time-scale separation allows the system to effectively behave as a single-population model governed by a stationary average coupling, whose macroscopic dynamics align perfectly with Ref.~\cite{hongMeanfieldBehaviorCoupled2012}. Thus, our findings establish these two models as the exact static and fast-switching limits of a unified dynamical switching network.

In addition to the multi-Poisson method, we also explored the circular cumulant truncation approach \cite{tyulkinaDynamicsNoisyOscillator2018}. While the first-order cumulant truncation yields results identical to the 1-Poisson method, higher-order truncations diverge at intermediate switching rates, rendering them inapplicable to our system. This breakdown is not merely a numerical artifact; as demonstrated in Ref.~\cite{goldobinOttantonsenAnsatzTruncation2019}, any finite truncation of circular cumulant expansions---except for the first-order OA case---is mathematically forbidden and intrinsically leads to divergence under certain conditions.

Finally, our theoretical framework can be readily generalized to systems featuring transitions among multiple coupling states. It also opens promising avenues for incorporating nonlinear chemical interaction mechanisms, such as multibody interactions, or nontrivial, state-dependent transition rates that introduce evolutionary game dynamics \cite{trippEvolutionaryKuramotoDynamics2022,antonioniCoevolutionSynchronizationCooperation2017}. These prospective extensions would bring the coupled oscillator model even closer to capturing the complexities of realistic biological and physical systems.

\section*{Acknowledgment}
We acknowledge funding from the Yunnan Fundamental Research Projects (Grant No. 202401AU070216).

\section*{Data availability}
There are no publicly available research data or software supporting this manuscript. Requests for further information or data should be sent to the authors.

\section*{Conflicts of interest}
Authors declare no conflict of interest.

\AddToHook{cmd/bibfont/after}{\linespread{0.97}\selectfont}

\ExplSyntaxOn
\cs_set_eq:NN \original_bibfield:nn \bibfield
\cs_set_protected:Npn \bibfield #1#2
  {
    \tl_set:Nn \l_tmpa_tl {#2}
    \str_if_eq:nnT {#1} {title}
      { \exp_args:Ne \tl_if_in:nnT { \tl_to_str:n {#2} } {?}
          { \tl_remove_once:Nn \l_tmpa_tl {,} } }
    \exp_args:NnV \original_bibfield:nn {#1} \l_tmpa_tl
  }
\ExplSyntaxOff
\bibliography{references}

\end{document}